# Access of a Millimeter-Wave Optical Vortex to the O–X Conversion Window under Injection Perpendicular to the Magnetic Field

Chenxu WANG[1)]*, Hiroaki NAKAMURA[1,2)], Shin KUBO[3)], Ryota USUI[2)] and Hideki KAWAGUCHI[4)]

*[1)]National Institute for Fusion Science, National Institutes of Natural Sciences, Toki, Gifu 509-5292, Japan*
*[2)]Nagoya University, Furo-cho, Chikusa-ku, Nagoya 464-8603, Japan*
*[3)]Chubu University, Kasugai, Aichi 487-8501, Japan*
*[4)]Muroran Institute of Technology, Muroran, Hokkaido 050-8585, Japan*

Full-wave three-dimensional finite-difference time-domain (FDTD) simulations are performed for a millimeter-wave optical vortex launched from a corrugated waveguide into an overdense magnetized plasma along the density gradient and perpendicular to the magnetic field. Beyond the O-mode cutoff, part of the power passes through the O–X mode conversion window around $\phi = \pm 90^\circ$, where the azimuthal wavevector is parallel to the magnetic field and the O–X conversion condition is satisfied. Since the parallel refractive index at radius $r$ is $n_\parallel = -(\nu/k_0 r)\sin\phi$, the waveguide radius and topological charge $\nu$ should be selected so as to fulfil $n_\parallel \approx n_{\parallel,\mathrm{opt}}$ at the radial power peak, to match the mode conversion condition. The matching condition, $a \approx \nu$ mm at 77 GHz and 2 T, is derived from the local refractive index on the ring and confirmed by an analytic scan, and the efficiency of an HE-mode vortex is shown to be bounded by its azimuthal power distribution.

Keywords: optical vortex, O–X mode conversion, overdense plasma, FDTD simulation

Electron cyclotron heating (ECH) of overdense plasmas relies on O–X(–B) mode conversion [1], which requires the optimum parallel refractive index $n_{\parallel,\mathrm{opt}} = \sqrt{Y/(1+Y)}$ with $Y = \omega_{ce}/\omega$ [2], and hence an obliquely tilted launcher. Tsujimura and Kubo showed, for a uniform cold plasma, that the helical wavefront of an optical vortex modifies the local refractive index, an effect that becomes significant as the topological charge increases, and suggested that a vortex O-mode can be converted into the X-mode at the upper-hybrid resonance [3], a suggestion that has yet to be verified with a density gradient and a cutoff. Our previous FDTD simulations showed that the power penetrating beyond the cutoff depends strongly on the topological charge $\nu$ [4,5]. A practical high-power vortex source is the $\mathrm{HE}_{m1}$ mode ($\nu = m - 1$) of a corrugated waveguide, which has a ring-shaped intensity profile [6], and high-power vortex beams have recently been used for ECH in Heliotron J [7]. Here we show by full-wave FDTD simulation that, under injection perpendicular to the magnetic field, the azimuthal wavevector $k_\phi \approx \nu/r$ of the vortex supplies $n_\parallel$ and gives access to O–X conversion windows on the ring.

Maxwell's equations are solved by 3D FDTD with a cold-plasma current equation including $\mathbf{J} \times \mathbf{B}_0$ [4]. A 77 GHz vortex is launched in a corrugated waveguide of radius $a$ and injected along $z$, through a vacuum gap of two wavelengths, onto a plasma with $B_0 = 2$ T along $x$ ($Y = 0.727$, $n_{\parallel,\mathrm{opt}} = 0.649$, $k_0 = 1614\ \mathrm{m}^{-1}$). The density rises as $n_e(z) = 2n_c\left[1 - e^{-(z-z_0)/d}\right]$ with $d = 0.5$ mm, so that the density scale length at the O-cutoff ($X \equiv n_e/n_c = 1$) is $L_n = d$ and the plateau ($X = 2$) is overdense. The launched field has the radial profile of the $\mathrm{HE}_{m1}$ mode but is linearly polarized along $x$, i.e. $\mathbf{E} \propto J_\nu\left(j_{\nu,1} r/a\right) e^{i\nu\phi}\, \hat{\mathbf{x}}$. The analytic model below ($L_n = 0.5$ and 5 mm) does not include the variation of the O-mode coupling along the ring due to the local polarization. The field at the observation planes reaches a steady state within about six wave periods, and $|E|^2$ is time-averaged over one period on two planes, about 0.3 mm in front of the O-cutoff ($X \approx 0.2$) and about 0.3 mm beyond it ($X \approx 1.5$). Both maps of each case are normalized by the maximum in front of the cutoff.

Figure 1 compares $|E|^2$ in front of and beyond the O-cutoff. For $\nu = 1$ [Fig. 1(a)], about 28% of $|E|^2$ in front of the cutoff remains beyond it, uniformly along the ring, since the steep gradient ($k_0 L_n \approx 0.8$) lets the evanescent field penetrate. For larger $\nu$ [Figs. 1(b), (c)], the field beyond the O-cutoff is enhanced on the upper and lower parts of the ring around $\phi = \pm 90^\circ$. On a ring of radius $r$, $k_\phi \approx \nu/r$, and the local refractive indices are $n_\parallel = -(\nu/k_0 r)\sin\phi$ and $n_y = (\nu/k_0 r)\cos\phi$. Where $n_y \neq 0$ the O-mode is reflected before $X = 1$ (at $X \approx 1 - n_y^2$), and only around $\phi = \pm 90^\circ$, where $n_y \approx 0$, can the Mjølhus condition $|n_\parallel| = n_{\parallel,\mathrm{opt}}$, $n_y = 0$ be met [1,2]. For $\nu = 1$, in contrast, $k_\phi/k_0 \approx 0.03$, so $n_y \approx 0$ and $n_\parallel \approx 0$ on the whole ring. Each part therefore reaches $X = 1$ and leaves the same evanescent field, but $n_\parallel \ll n_{\parallel,\mathrm{opt}}$, so there is no conversion window. For a plane O-mode wave the transmission through the evanescent layer is [1,2]

$$T = \exp\left(-\pi k_0 L_n \sqrt{Y/2}\, \Delta\right), \tag{1}$$

with $\Delta = 2(1+Y)\left(|n_\parallel| - n_{\parallel,\mathrm{opt}}\right)^2 + n_y^2$, valid for $k_0 L_n \gg 1$. Requiring $|n_\parallel| = n_{\parallel,\mathrm{opt}}$ at $\phi = \pm 90^\circ$ gives $r_{\mathrm{ring}} = \nu/\left(k_0 n_{\parallel,\mathrm{opt}}\right) = 0.955\,\nu$ mm at 77 GHz and $Y =$

**Corresponding author’s e-mail: wang.chenxu@nifs.ac.jp*

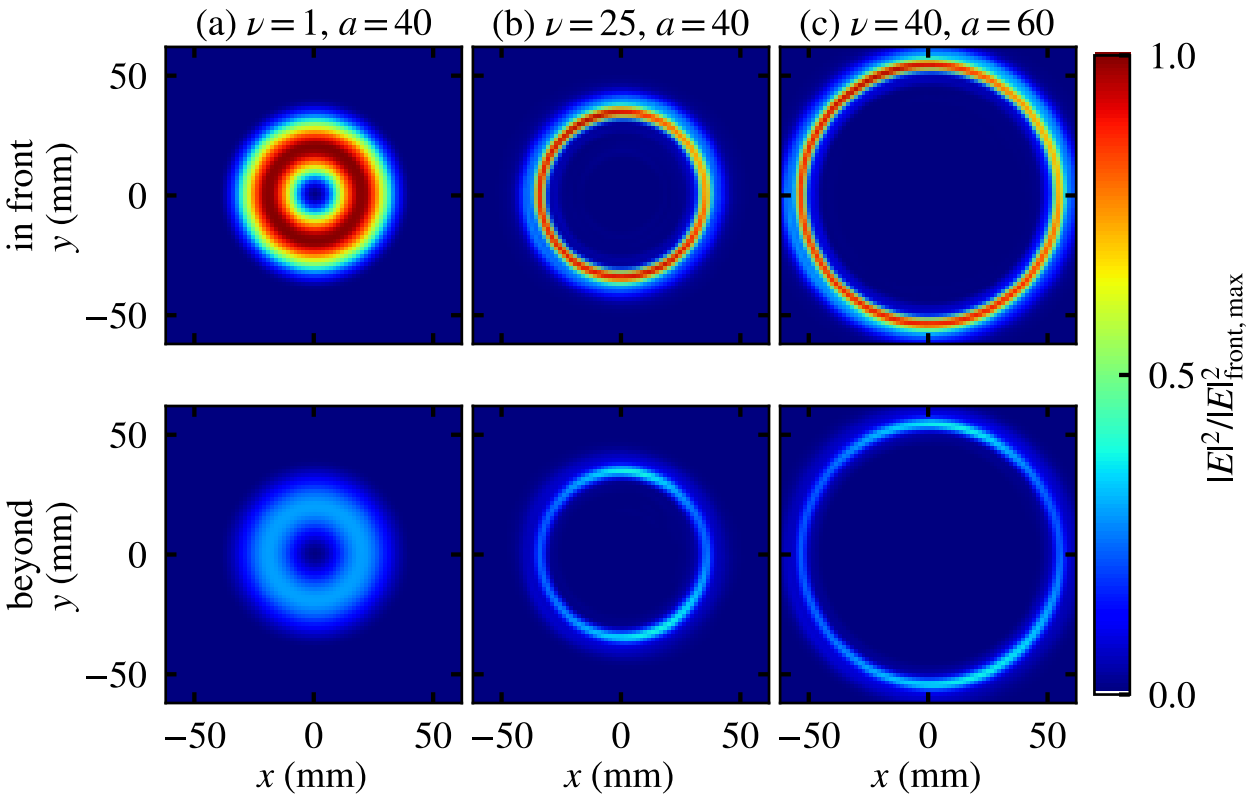

Fig. 1 FDTD results ($\mathbf{B}_0 \parallel x$, $L_n = 0.5$ mm). $|E|^2$ on the planes about 0.3 mm in front of (top) and beyond (bottom) the O-mode cutoff, normalized in each column by the maximum in front of the cutoff. (a) $\nu = 1$, $a = 40$ mm, (b) $\nu = 25$, $a = 40$ mm and (c) $\nu = 40$, $a = 60$ mm.

0.727. The field of an HE mode, which is proportional to $J_\nu(j_{\nu,1} r/a)$, peaks at $r_{\text{ring}} = a\, j'_{\nu,1}/j_{\nu,1}$, so the matched radius is $a_m = 0.955\, \nu\, j_{\nu,1}/j'_{\nu,1}$ mm, i.e. $a_m \approx \nu$ mm for large $\nu$. The local wavevector on the ring is then tilted from the beam axis by $\sin^{-1} n_{\parallel,\text{opt}}$ (about 40° here), so a full-wave treatment is required. Figure 2 shows the efficiency $\eta = \int PT\, r\, dr\, d\phi / \int P\, r\, dr\, d\phi$, where $P \propto J_\nu^2(j_{\nu,1} r/a)$ is the power density of the HE mode and $T$ is evaluated with the local $n_\parallel$ and $n_y$. For $L_n = 0.5$ mm as in FDTD [Fig. 2(a)], the high-efficiency band is broad, and $\eta$ for the cases of Figs. 1(a)–(c) is 0.12, 0.46 and 0.48, although $k_0 L_n \approx 0.8$ is outside the validity of Eq. (1). For $L_n = 5$ mm [Fig. 2(b)], the band becomes narrow and follows $a_m$, and within the computed range ($\nu \leq 50$) the maximum is 0.21 at $\nu = 50$ and $a = 52$ mm ($a_m = 51.5$ mm). On the matched ring, $T$ is a Gaussian in the angular distance from $\phi = \pm 90^\circ$ with a half-width of about $20^\circ$ for $L_n = 5$ mm, so that for uniform azimuthal power $\eta$ is limited to about 0.22, which the scan approaches as $\nu$ increases. This bound can be overcome by concentrating the launched power toward $\phi = \pm 90^\circ$.

To quantify the azimuthal selectivity in FDTD, $|E|^2$ is averaged over $\pm 3$ mm around the ring radius in $5^\circ$ bins of $\phi$, and the ratio $R(\phi) = |E|^2_{\text{beyond}}/|E|^2_{\text{front}}$ between the two planes of Fig. 1 is evaluated. For $\nu = 1$, $R \approx 0.28$ on the whole ring. For $\nu = 25$ and 40 [Figs. 1(b), (c)], $R$ is 0.38–0.41 around $\phi = \pm 90^\circ$, and decreases to 0.25–0.30 at $\phi = 0^\circ$ and $180^\circ$. The ring in front of the cutoff is itself weakly modulated (by about 10%) due to the propagation effect from the injection point to the cutoff, but this modulation is not peaked at $\phi = \pm 90^\circ$ and thus does not cause the enhancement in $R$. In 35 cases with $\nu = 1$–$50$ and $a = 10$–$100$ mm, the modulation depth of $|E|^2$ beyond the cutoff, $M = (|E|^2_{\text{max}} - |E|^2_{\text{min}})/(|E|^2_{\text{max}} + |E|^2_{\text{min}})$, is $M \leq 0.07$ for $\nu = 1$, whereas for $\nu \geq 5$ the maximum lies near $\phi = \pm 90^\circ$, and $M$ increases with $\nu$ and as $a$ approaches $a_m$, reaching 0.28–0.33 for $a \approx 1.2$–$1.6\, a_m$. These trends agree qualitatively with the analytic model. For $a \lesssim a_m$, close to the waveguide cutoff, the maximum shifts away from $\phi = \pm 90^\circ$. This shift, possibly due to the polarization of the strongly tilted local wave or the HE-mode structure near cutoff, will be examined in future work. The field beyond the cutoff shows where the wave reaches the conversion layer and is not itself a measure of the conversion efficiency.

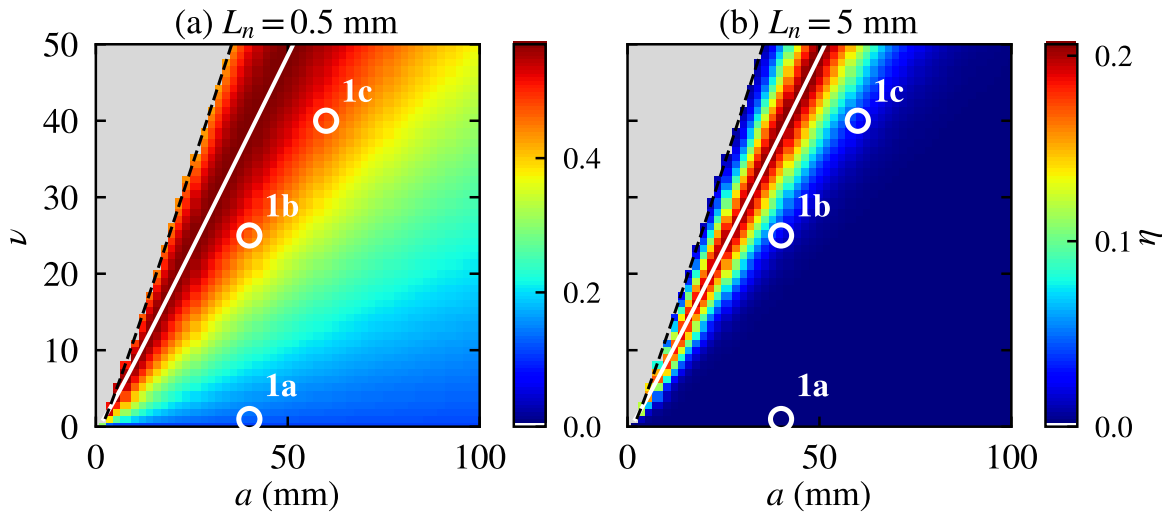

Fig. 2 Analytic O–X conversion efficiency $\eta$ of HE modes for (a) $L_n = 0.5$ mm and (b) $L_n = 5$ mm. White solid line: matched radius $a_m$. Black dashed line and gray region: waveguide cutoff. Open circles: cases of Fig. 1.

In summary, a millimeter-wave vortex injected perpendicular to the magnetic field satisfies the O–X conversion condition only around $\phi = \pm 90^\circ$ on the ring, where the azimuthal wavevector is parallel to the magnetic field, and FDTD shows that the field beyond the cutoff is enhanced there, whereas it is azimuthally uniform for $\nu = 1$. For corrugated waveguide HE modes the matching condition is $a \approx \nu$ mm at 77 GHz and 2 T, and the efficiency of an HE-mode vortex is bounded by its azimuthal power distribution. These results provide a design guideline for vortex launchers for O–X heating without an oblique launcher. The same analytical optimization procedure has been applied to the Laguerre–Gaussian (LG) beam, neglecting propagation effects up to the cutoff layer. FDTD simulations using the LG beam will soon be performed to compare the numerical and analytical results.

The computation was performed using Research Center for Computational Science, Okazaki, Japan (Project: 25-IMS-C100) and Plasma Simulator of NIFS. The research was supported by KAKENHI (Nos. 21H04456, 22K03572, 23K03362, 23K11190, 24K00613, 25H01640), by the NINS program of Promoting Research by Networking among Institutions (01422301), and by the NIFS Collaborative Research Programs (NIFS24KIG002, NIFS25KIST062, NIFS25KIIT019).